\documentclass[12pt,letterpaper]{article}
\usepackage[T1]{fontenc}
\usepackage[margin=0.9in,top=0.88in,bottom=0.93in,footskip=29pt]{geometry}
\usepackage{amsmath}
\usepackage{newtxtext,newtxmath}
\usepackage{microtype}
\usepackage{graphicx}
\usepackage[percent]{overpic}
\usepackage{array,booktabs,tabularx,caption,placeins,needspace}
\usepackage[numbers,sort&compress]{natbib}
\usepackage{xcolor}
\definecolor{linkblue}{HTML}{144B73}
\usepackage[colorlinks=true,allcolors=linkblue,bookmarksnumbered=true]{hyperref}
\usepackage{xurl}
\hypersetup{pdftitle={Resonant sideband delays in krypton},pdfauthor={Aaron T. Bondy and Klaus Bartschat}}
\newcommand{\doi}[1]{\href{https://doi.org/#1}{doi:\nolinkurl{#1}}}
\newcolumntype{L}{>{\raggedright\arraybackslash}X}
\newcommand{\tablefooter}[1]{\par\smallskip{\small #1\par}}
\newcommand{\authorcontributions}[1]{\par\smallskip\noindent\textbf{Author contributions.} #1\par}
\newcommand{\funding}[1]{\par\smallskip\noindent\textbf{Funding.} #1\par}
\newcommand{\dataavailability}[1]{\par\smallskip\noindent\textbf{Data availability.} #1\par}
\newcommand{\acknowledgments}[1]{\par\smallskip\noindent\textbf{Acknowledgments.} #1\par}
\newcommand{\conflictsofinterest}[1]{\par\smallskip\noindent\textbf{Conflicts of interest.} #1\par}
\begin{document}
\begin{center}
{\LARGE\bfseries Resonant sideband delays in krypton\par}
\vspace{0.7em}
{\large Aaron T. Bondy and Klaus Bartschat\par}
\vspace{0.45em}
{\itshape Department of Physics and Astronomy, Drake University, Des Moines, IA 50311, USA\par}
\smallskip
{\small\href{mailto:aaron.bondy@drake.edu}{aaron.bondy@drake.edu}\par}
\end{center}
\begin{abstract}
We studied the relative delay $t_{3/2}-t_{1/2}$ between the angle-integrated yield maxima of krypton sideband~10 as the ninth harmonic (H9) of the infrared field traversed the Rydberg series between the fine-structure thresholds.
We combined the B-spline $R$-matrix (BSR) and $R$-matrix with time dependence (RMT) codes.
Between fundamental photon energies of 1.580 and 1.590~eV, second-order perturbation theory predicted a negative-to-positive crossing for all three multielectron models and both pulse descriptions.
Biswas et~al.\ [Phys. Rev. Research 8, 023058 (2026)] measured the opposite peak ordering at both energies.
The nearest lower-energy crossing (1.575--1.577~eV) had the experimentally inferred direction.
One model reproduced six resonance energies with a root-mean-square deviation of 1.9~meV.
For this model and the reconstructed train, lowering both photoelectron integration windows by 80~meV recovered the measured ordering but excluded the nominal sideband centers.
Lowering H9 alone by 72~meV preserved both calculated signs.
With narrow harmonics and fixed carrier-envelope phases, the $j=1/2$ maximum moved about 400~attoseconds~(as) earlier in both BSR--RMT and single-active-electron calculations.
For the reconstructed train, perturbation theory gave an advance of about 150~as.
With narrow harmonics, removing direct interchannel coupling reduced the $j=3/2$ motion but preserved the reversal in both models tested.
\end{abstract}

\section{Introduction}\label{sec:introduction}

In lowest order, two paths contribute to the same even-order sideband $2q$ in the photoelectron spectrum.
Either the atom absorbs a photon from harmonic $2q-1$ of the extreme-ultraviolet (XUV) pump and an infrared (IR) photon, or it absorbs a photon from harmonic $2q+1$ and emits an IR photon.
As the delay between the XUV pulse train and IR probe is changed, the resulting interference causes an oscillation in the sideband yield at twice the IR frequency. The phase determines where the peak occurs in time.
This technique, reconstruction of attosecond beating by interference of two-photon transitions (RABBITT), was first utilized in the characterization of attosecond pulse trains~\cite{paul,muller}.

Kl\"under et~al.~\cite{klunder} measured a relative photoemission delay between the $3\mathrm{s}$ and $3\mathrm{p}$ subshells of argon by comparing sideband phases.
Spin--orbit splitting enables these measurements within a single subshell~\cite{jordan,turconi}.
Ionization of Kr via the removal of a $4\mathrm{p}$ electron, for example, leaves the Kr$^+$ ion in either of the $4\mathrm{p}^5\,{}^2\mathrm{P}^{\mathrm{o}}_j$ levels, with $j=3/2$ or $1/2$.
The two features within a given sideband occur at different ejected electron energies due to the different threshold energies ($j=3/2$ is the lower-lying ionic level), and can therefore be resolved~\cite{baggashKr}.

\begin{figure}[!tbp]
\centering
\includegraphics[width=\linewidth]{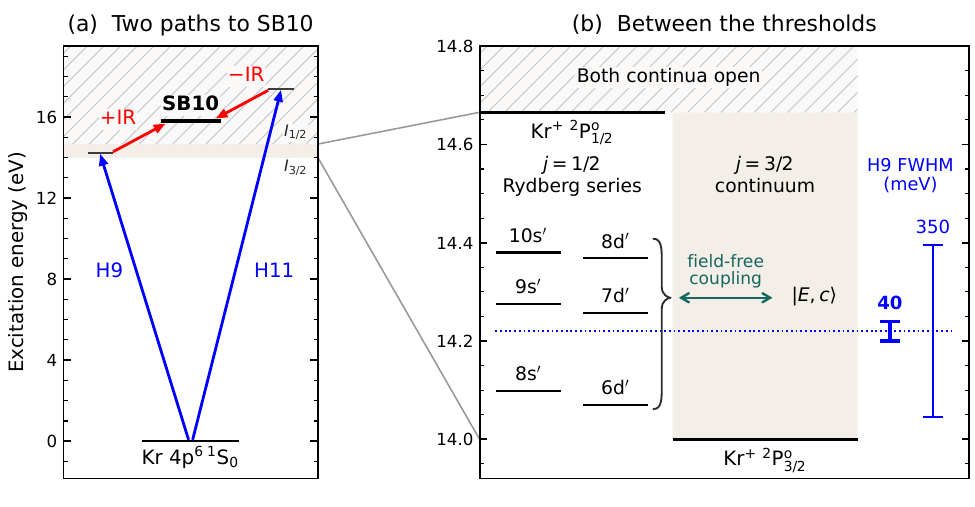}
\caption{SB10 in Kr at $\hbar\omega=1.580$~eV.
(a) Absorption of H9 or H11 with IR absorption or emission, respectively. In the pale shaded region, only the $j=3/2$ continuum is open. In the hatched region, both continua are open.
(b) Zoomed-in view of the indicated threshold region. The dipole-accessible Rydberg states, shown at field-free energies~\cite{ito}, can autoionize into a state $|E,c\rangle$ of the same energy and symmetry in channel $c$ of the $j=3/2$ continuum.
The dotted line indicates the nominal center of H9 (14.220~eV) at a fundamental photon energy of 1.580~eV. The bars show the full widths at half maximum (FWHM) of H9 for narrow harmonics and the reconstructed train (Section~\ref{sec:fields}).}
\label{fig:1}
\end{figure}

The position of the lower harmonic relative to threshold determines which intermediate states are involved.
Above threshold, the connection of two continuum states is well studied~\cite{dahlstrom}, and the phase can vary rapidly over autoionizing resonances~\cite{kotur,gruson}.
In under-threshold schemes, a below-threshold harmonic can excite Rydberg states, which can then be ionized by the IR probe~\cite{swoboda,kheifetsbray,kheifetsAr}.
For the IR energies considered here, sideband~10 (SB10) is the first sideband above both thresholds in krypton (Fig.~\ref{fig:1}).
The eleventh harmonic (H11) is above the two thresholds, while the ninth (H9) lies between them.
H9 can either eject an electron into the $j=3/2$ continuum directly or excite dipole-accessible $n\mathrm{s}^\prime$ and $n\mathrm{d}^\prime$ Rydberg states, which converge to the $j=1/2$ threshold~\cite{ito,maedaKr}.
In addition to being ionized by the IR probe, these Rydberg states can also autoionize directly into the $j=3/2$ continuum~\cite{fidler}.

Biswas et~al.~\cite{biswas} measured angle-resolved and angle-integrated RABBITT delays in krypton.
They found that, in angle-integrated SB10, the $j=1/2$ ionic signal peaked first at a fundamental IR energy of 1.58~eV, but the $j=3/2$ signal peaked first at 1.59~eV.
This 10~meV change in the IR energy moved the nominal center of H9 by 90~meV, across the $7\mathrm{d}^\prime$ and $9\mathrm{s}^\prime$ resonances~\cite{ito,maedaKr}.
Their single-active-electron (SAE) calculations showed a rapidly varying $j=1/2$ phase as this series was scanned and a more regular $j=3/2$ response (Figs.~4 and 9 of Ref.~\cite{biswas}).
Biswas et~al.\ reported agreement of their calculations with their measurements for IR photon energies about 30~meV below the measured values.

Motivated by this work, we investigated (i) where the two ionic maxima in SB10 exchanged order as H9 was swept through the Rydberg series and (ii) which peak drove the reversals.
We used the B-spline $R$-matrix (BSR) code~\cite{bsr} for atomic structure and the $R$-matrix with time dependence (RMT) code~\cite{rmt} for propagation.
Recently developed interfaces allowed us to use the same BSR model in stationary calculations~\cite{bondyAtoms} and in time-dependent propagation (BSR--RMT)~\cite{bondyMulti}.
We used BSR--RMT and stationary second-order perturbation theory (PT) to compute delays for three multielectron models with narrow harmonics.
We also performed time-dependent simulations using our own SAE code.
In PT, we scanned the fundamental photon energy using both narrow harmonics and a reconstructed pulse train.

\section{Methods}\label{sec:methods}

\subsection{Two paths to SB10}\label{sec:paths}

As in the experiment~\cite{biswas}, the IR and XUV pulses shared a fundamental frequency~$\omega$ and a linear polarization along~$z$.
Here a positive delay $\tau$ means that the IR envelope reaches its maximum later than the XUV envelope.
Both paths in Fig.~\ref{fig:1}a transfer $10\,\hbar\omega$ (at the nominal frequencies) and interfere in the common final channel.
The ionic and total electronic angular momenta are denoted by $j$ and $J$, respectively.
In lowest order, in the combined $(N+1)$-electron system ($N=35$), the two dipole transitions connect the $J^\pi=0^+$ ground state via intermediate $1^-$ states to $0^+$ and $2^+$ final states.

\subsection{Atomic structure and time propagation}\label{sec:models}

In the present BSR--RMT calculations, only the one-body nuclear spin--orbit term of the Breit--Pauli Hamiltonian was retained.
This gives the leading splitting of the Kr$^+$ doublet and allows for mixing of different $LS$ terms with the same $J^\pi$ in Kr~\cite{wragg,bondyMulti}.
The multielectron Hamiltonian and time-dependent Schr\"odinger equation in the length gauge (in atomic units) are
\begin{equation}\label{eq:bsr}
\begin{aligned}
 H_{\mathrm{at}}&=H_{\mathrm{NR}}+\frac{\alpha^2 Z}{2}\sum_i
       \frac{\boldsymbol{\ell}_i\!\cdot\!\boldsymbol{s}_i}{r_i^3},\\
 i\partial_t\Psi(t;\tau)&=\left[H_0+F(t;\tau)D_z\right]\Psi(t;\tau).
\end{aligned}
\end{equation}
$H_{\mathrm{NR}}$ is the nonrelativistic Hamiltonian, $Z=36$, $\alpha$ is the fine-structure constant, and $D_z=\sum_{i=1}^{N+1} z_i$ is the $N+1$-electron dipole operator in length form.
$H_0$ is the field-free Hamiltonian obtained from $H_{\mathrm{at}}$ with the energy adjustments described below.
Section~\ref{sec:fields} describes the electric field $F(t;\tau)$.

The Kr$^+$ target used here contained the two $4\mathrm{p}$-hole levels that are accessible at SB10~\cite{nistKr}, along with the higher-lying $4\mathrm{s}$-hole level, which has closed channels at this energy.
Within the $R$-matrix radius, BSR formed 36-electron Kr states from antisymmetrized products of target states coupled to an orbital describing the outer electron~\cite{bsr}.
In $jK$ coupling, the total electronic angular momentum of the target, $j$, first combines with the orbital angular momentum of the outgoing electron, $\ell$, giving $K$, which then combines with the electron's spin ($s=1/2$) to give $J$.
Localized $N+1$-electron configuration state functions (CSFs) can be included in the inner region to describe correlation~\cite{bsr}.

\begin{table}[!b]
\caption{Ionic and neutral BSR krypton models.
All models include the $4\mathrm{s}^24\mathrm{p}^5\,{}^2\mathrm{P}^{\mathrm{o}}_{3/2,1/2}$ doublet along with the
$4\mathrm{s}4\mathrm{p}^6\,{}^2\mathrm{S}_{1/2}$ level of Kr$^+$.
These three levels yield 3, 7, and 8 electron--ion channels in the
$J^\pi=0^+$, $1^-$, and $2^+$ symmetries, respectively.}\label{tab:1}
\setlength{\tabcolsep}{5pt}
\renewcommand{\arraystretch}{1.15}
\renewcommand{\tabularxcolumn}[1]{p{#1}}
\begin{tabularx}{\linewidth}{@{}>{\raggedright\arraybackslash}p{.213\linewidth}>{\raggedright\arraybackslash}p{.346\linewidth}L@{}}
\toprule
\textbf{Model} & \textbf{Kr$^+$} & \textbf{Neutral Kr}\\
\midrule
Reference
 & One CSF per target state. All orbitals were optimized on the $4\mathrm{s}^24\mathrm{p}^5\,{}^2\mathrm{P}^{\mathrm{o}}$ term.
 & A single $4\mathrm{s}^24\mathrm{p}^6\,{}^1\mathrm{S}_0$ perturber built from the ionic orbitals was added.\\
\addlinespace[.55em]
Neutral CI
 & Identical to the Reference model.
 & Same ground state as Reference, with 79 additional perturbers in the intermediate $1^-$ symmetry.\\
\addlinespace[.55em]
Correlated ion and neutral (C360)
 & 34 CSFs in each $4\mathrm{p}$-hole state (the entry to the right describes the $4\mathrm{p}$ orbital). The $4\mathrm{s}$-hole level contains a single $4\mathrm{s}4\mathrm{p}^6$ CSF, as in Reference.
 & The neutral and ionic systems employed the same $4\mathrm{p}$ orbital optimized on neutral Kr. The neutral symmetries $0^+$ ($1^-$) had 84 (360) perturbers added.\\
\bottomrule
\end{tabularx}
\par\smallskip
\tablefooter{CI and CSF stand for configuration interaction and configuration state function, respectively.\\
In BSR, perturbers are localized CSFs added to improve short-range correlation in the neutral system~\cite{bsr}.}
\end{table}

We varied the description of correlation in Kr and Kr$^+$ in three models (Table~\ref{tab:1}).
In the Reference model, the occupied orbitals were optimized by minimizing the energy of the ionic $4\mathrm{s}^24\mathrm{p}^5\,{}^2\mathrm{P}^{\mathrm{o}}$ term.
The $4\mathrm{s}$ and $4\mathrm{p}$ orbitals were subsequently refined for the same term with the core through $3\mathrm{d}$ fixed.
We used the nonrelativistic multiconfiguration Hartree--Fock (MCHF) package~\cite{FroeseFischer2007,ZatsarinnyFischer2009} for the orbitals. For Reference and Neutral CI, the MCHF routines \texttt{BREIT} and a modified version of \texttt{CI}~\cite{bondyMulti} generated the ionic fine structure.
The Neutral CI model used the Reference target and neutral ground state but added 79 localized CSFs to the intermediate $1^-$ symmetry in neutral krypton.

The C360 model emphasized correlation in both Kr and Kr$^+$.
The $4\mathrm{p}$ and $4\mathrm{d}$ orbitals were optimized on the neutral ground state via an MCHF expansion including $4\mathrm{p}^6$ and $4\mathrm{p}^44\mathrm{d}^2$, with shells up to and including $4\mathrm{s}$ frozen.
The final expansions for both the ion and the neutral used the new $4\mathrm{p}$ orbital but retained the original compact $4\mathrm{d}$ orbital.
We employed BSR to construct the Hamiltonian and overlap matrices from which we obtained the ionic CI coefficients.
We selected the 360 localized $1^-$ CSFs with the largest sums of squared coefficients over inner-region eigenstates up to 2~eV above the $j=1/2$ threshold.

The absolute ionization energies depend on the choice of orbitals, the balance of correlation between Kr and Kr$^+$, and the relativistic terms included.
To compare the Rydberg spectra of the three models relative to the same limit, we imposed the Reference ionic spacings before inner-region diagonalization.
This gave upper ionization energies of 14.124~eV for the Reference and Neutral CI models and 14.462~eV for the C360 model.
We then lowered only the neutral ground-state energy by about 0.541~eV in Reference and Neutral CI and 0.204~eV in C360 to place the upper $j=1/2$ limit at the experimental value $I_{1/2}=14.6655$~eV~\cite{yoshino}.
This choice gave $I_{3/2}=14.0028$~eV in all three BSR models. 
The ground-state energy cancels when measuring the energy of a Rydberg state relative to its parent threshold.
Individual $n\mathrm{s}^\prime$ or $n\mathrm{d}^\prime$ states were not further adjusted within any model.
Section~\ref{sec:sensitivity} reports the sensitivity of the delays to the ionic splitting and to selected additional Breit--Pauli terms.

We used an $R$-matrix radius of 40~a.u., 131 ninth-order B-splines, and initial and maximum knot spacings of $0.125/Z$ and 0.5~a.u.
RMT~\cite{rmt} received as input the BSR eigenenergies, dipole matrix elements, and surface amplitudes prepared by the BSR--RMT interface~\cite{DelValle2025,bondyMulti}.
In the main BSR--RMT calculations, the outer electron was propagated nonrelativistically (while retaining the fine-structure thresholds) using a grid spacing of 0.25~a.u., a time step of 0.0005~a.u. (increased to 0.001~a.u. after startup for C360 only), and $J\leq2$.

In SAE, a separate calculation was carried out for an active $4\mathrm{p}$ electron in each fine-structure ionic potential. The $4\mathrm{p}$ electron evolved in the corresponding potential $V_j(r)$ according to
\begin{equation}\label{eq:sae}
 i\partial_t\psi_j(t;\tau)=\left[\frac{\boldsymbol p^2}{2}+V_j(r)+zF(t;\tau)\right]\psi_j(t;\tau).
\end{equation}
We employed the potential form of Muller~\cite{muller}, which was also used by Biswas et~al.~\cite{biswas},
$V_j(r)=-[1+b_j e^{-r}+(35-b_j)e^{-5.50\,r}]/r$.
We then fitted the coefficients $b_j$ to the NIST binding energies~\cite{nistKr} on a uniform 0.01~a.u.\ mesh, giving $b_{1/2}=9.234$ and $b_{3/2}=9.078$.

We propagated the wavefunction on a variable radial mesh as described by Douguet et~al.~\cite{atoms12070034}.
On this mesh the binding energies still agreed with NIST to within 0.5~meV.
We used a time step of 0.05~a.u. and a smallest radial step of 0.01~a.u. near the nucleus, letting the latter grow slowly to 0.1~a.u. at large distances.
The problem was treated in a box of radius 8000~a.u., with a soft absorber starting at 7700~a.u.
For the narrow harmonics, we propagated the wavefunction for $13\,262.5$~a.u.
At the end of the propagation, the norm differed from unity by less than $10^{-8}$.

For linear polarization, $m$ is conserved and the $m=\pm1$ spectra are identical.
We projected the final wavefunctions for $m=0$ and 1 onto distorted Coulomb waves.

\subsection{Specification of pulses used}\label{sec:fields}

We chose \emph{narrow harmonics} with a spectral intensity full width at half maximum (FWHM) of 40~meV to resolve the influence of the Rydberg states over the 90~meV step in H9 corresponding to an IR change of 10~meV from 1.580 to 1.590~eV.
Placing the center of the XUV at $t=0$, the field from the total (XUV+IR) pulse is
\begin{equation}\label{eq:field}
\begin{aligned}
 F(t;\tau)&=e^{-2\ln 2\,(t/\tau_X)^2}
       \sum_{h=9,11,13}F_h\cos(h\omega t)+F_{\rm IR}(t;\tau),\\
 F_{\rm IR}(t;\tau)&=
 \begin{cases}
 F_0\cos^2\!\left[\pi(t-\tau)/T_{\rm IR}\right]\cos[\omega(t-\tau)], & |t-\tau|<T_{\rm IR}/2,\\
 0, & \text{otherwise}.
 \end{cases}
\end{aligned}
\end{equation}
We included H13 to examine SB12 as a check between the two time-dependent approaches.
The XUV harmonics had a Gaussian envelope with a temporal intensity 
FWHM \hbox{$\tau_X=45.6$~fs}.
The IR duration $T_{\rm IR}$ was chosen to give a temporal intensity FWHM of about 40~fs, corresponding to a spectral intensity FWHM of about 54~meV.
BSR--RMT and SAE used these identical fields.

We adopted a peak IR intensity of $10^{11}\,\mathrm{W\,cm^{-2}}$, matching the reported estimate in Ref.~\cite{biswas}.
As the harmonic intensities are not specified in Ref.~\cite{biswas}, we assumed a peak intensity of $10^9\,\mathrm{W\,cm^{-2}}$ for each.
In the monochromatic two-path limit, varying the ratio of the harmonic field amplitudes $F_9/F_{11}$ at fixed phases does not change the interference (RABBITT) phase.
The yields in different pathways are modified when this ratio changes.
With finite pulses, the complex spectral shape and phases of the harmonics can also affect the extracted phase~\cite{isinger}.

A second pulse description, which we term the \emph{reconstructed train}, was tested in PT only.
In Ref.~\cite{biswas}, the fundamental photon energies were determined from the central wavelengths measured with a near-IR spectrometer, whereas the harmonic centers (most importantly H9) were estimated~\cite{sandhuPC}.
We combined Eq.~(2) of Ref.~\cite{biswas} with A.~Sandhu's estimates of the spectral intensity FWHM, about 350~meV per harmonic and 40~meV for the IR probe~\cite{sandhuPC}.
The vector potential describing the XUV consisted of 41 pulses of alternating polarity separated by $\pi/\omega_c$, where $\omega_c$ is the IR carrier frequency. Each pulse had a carrier photon energy $\hbar\omega_x=24$~eV and a Gaussian envelope parameter $\tau_x=100$~attoseconds~(as).
The vector potential of the IR probe is
$A_{\rm IR}(t;0)=-(F_0/\omega_c)\sin(\omega_c t)\cos^2(\pi t/T_{\rm IR})$ for $|t|<T_{\rm IR}/2$ and zero otherwise.

The spectral maxima shift slightly when the vector potentials are differentiated to give the electric field.
In our calculations, $\omega_c$ was chosen such that the IR electric-field spectrum peaked at exactly $\hbar\omega$.
The Gaussian train envelope parameter $\tau_T=5.21$~fs and IR duration $T_{\rm IR}=149$~fs were adopted to reproduce the estimated bandwidths.
The peak IR intensity was kept at $1\times10^{11}\,\mathrm{W\,cm^{-2}}$, as for narrow harmonics, and $2.5\times10^{10}\,\mathrm{W\,cm^{-2}}$ was used for the entire XUV train.
The pulse-train model determines the relative strengths and phases of the harmonics.
Throughout the scan, H9 in the reconstructed electric-field spectrum peaked approximately 3.2~meV above $9\,\hbar\omega$, and the peak spectral intensity of H11 was approximately 2.3 times that of H9.

\subsection{Finite-bandwidth perturbation theory}\label{sec:pt}

In second-order PT, we summed amplitudes for a given final channel at an excitation energy $E=I_j+\epsilon$ above the neutral ground state, where $\epsilon$ is the kinetic energy of the ejected electron and $j$ is the angular momentum of the residual ion.
For an XUV photon energy $\epsilon_X$, the IR contribution $\epsilon_I=E-\epsilon_X$ is positive (negative) for absorption (emission).
Centering the fields at zero, we employed $\widetilde F(\epsilon')=\int dt\,F(t)e^{i\epsilon't/\hbar}$.
The amplitude of channel $c$, when the IR probe is delayed by $\tau$~\cite{jimenez}, is 
\begin{equation}\label{eq:amplitude}
\begin{aligned}
 \mathcal A_c^{(2)}(E,\tau)&\propto\int_0^\infty d\epsilon_X\,
 \widetilde F_{\rm XUV}(\epsilon_X)\widetilde F_{\rm IR}(\epsilon_I)
 e^{i\epsilon_I\tau/\hbar}\, M_c(E;\epsilon_X,\epsilon_I),\\
 M_c(E;\epsilon_X,\epsilon_I)&=\sum_n\langle f_{cE}|D_z|n\rangle
 \langle n|D_z|g\rangle\\[-1pt]
 &\quad\times\left[\frac{1}{E_g+\epsilon_X-E_n+i0^+}
                  +\frac{1}{E_g+\epsilon_I-E_n+i0^+}\right].
\end{aligned}
\end{equation}
The denominators represent orderings where the XUV and IR come first, respectively.
The ground state $g$ is connected to the energy-normalized final scattering state $f_{cE}$ via dipole-accessible discrete and continuum intermediate states $n$.
$E_g$ and $E_n$ are field-free energies.
The Schr\"odinger equation was solved at $E_g+\epsilon_X$ or $E_g+\epsilon_I$ with source $D_z|g\rangle$ and outgoing boundary condition $+i0^+$ (Appendix~\ref{app:numerics}).

To calculate SB10 yields, we integrated over the spectra of H9 and H11 for the narrow harmonics.
In the reconstructed train, we integrated over the full relevant XUV spectrum.
Competing paths interfere when we take the squared modulus of their summed amplitude to give the signal in each final channel.
Upon integrating over angles and summing over magnetic substates, orthogonal channels contribute incoherently~\cite{bhartiPhase}, giving~\mbox{$dP_j/d\epsilon\propto\sum_{c\in j}|\mathcal A_c^{(2)}(E,\tau)|^2$}.

\subsection{SB10 yields and extraction of delays}\label{sec:extraction}

In BSR--RMT, about 77~fs after the center of the XUV pulse, we projected the outer-region wavefunction onto Coulomb functions beyond 168~a.u. and summed the channel probabilities for each ion.
In SAE, we combined the magnetic-substate spectra for each ionic threshold according to $(2j+1)(P^{(j)}_0+2P^{(j)}_1)/3$, where $P^{(j)}_m$ is the ejected electron spectrum for magnetic quantum number $m$ and $P^{(j)}_{-1}=P^{(j)}_1$.

Biswas et~al.~\cite{biswas} subtracted the XUV-only spectrum at each delay, normalized the differential spectrogram to a constant maximum, and filtered it to retain the DC and $2\omega$ components.
They used 100~meV windows around the sideband peaks (their Fig.~2).
For all methods, we centered windows of the same width $W$ at $\epsilon_{10,j}=10\,\hbar\omega-I_j$, using the BSR thresholds.
We fitted each integrated yield by least squares at fixed frequency $2\omega$,
\begin{equation}\label{eq:delay}
\begin{aligned}
 Y_j(\tau)&=\int_{\epsilon_{10,j}-W/2}^{\epsilon_{10,j}+W/2}
                      \frac{dP_j(\epsilon,\tau)}{d\epsilon}\,d\epsilon,\\
 Y^{\rm fit}_j(\tau)&=A_j+B_j\cos(2\omega\tau-\phi_j),\qquad B_j\geq 0,\\
 \Delta\tau_{\rm SB10}&=(\phi_{3/2}-\phi_{1/2})/(2\omega).
\end{aligned}
\end{equation}
Since maxima repeat every half cycle, the shortest signed separation was used, with \mbox{$\phi_{3/2}-\phi_{1/2}$} in $(-\pi,\pi]$.
As in Ref.~\cite{biswas}, $\Delta\tau_{\rm SB10}=t_{3/2}-t_{1/2}$ is positive when the $j=3/2$ peak occurs later.
To follow the maxima $t_j$ nearest $\tau=0$ between scans, we held the carrier-envelope phases fixed.

In most cases, we sampled six delays, $\tau=nT/12$ with $T=2\pi/\omega$ and $n=-3,-2,-1,0,1,2$.
For these six equally spaced delays, subtracting a delay-independent background, multiplying the entire trace by a single positive factor, and retaining only the DC and $2\omega$ components leave the fitted phase unchanged.
In two BSR--RMT cases, which are computationally very expensive, we used fewer delays, namely $n=-3,\ldots,1$ for Neutral CI at 1.590~eV and $n=-2,0,2$ for C360 at 1.580~eV.
In the latter case, three data points determine $A_j$, $B_j$, and $\phi_j$ exactly, but with no residual check.

To accelerate the implementation of the finite-pulse PT formalism~\cite{jimenez}, OpenAI Codex v6 was used to generate the first version of the code that evaluates Eq.~\eqref{eq:amplitude}, which we carefully reviewed.
The PT implementation gave good overall agreement with the independently obtained BSR--RMT results, as discussed in the subsequent Results section.
The same version of Codex was used in a separate chat to generate additional atomic models according to our suggestions (Appendix~\ref{app:numerics}).
Another chat assisted with the preparation of plotting scripts for the figures contained in this manuscript.

\section{Results}\label{sec:results}

\subsection{Field-free resonances sampled by H9}\label{sec:resonances}

\begin{figure}[!tbp]
\centering
\includegraphics[width=\linewidth]{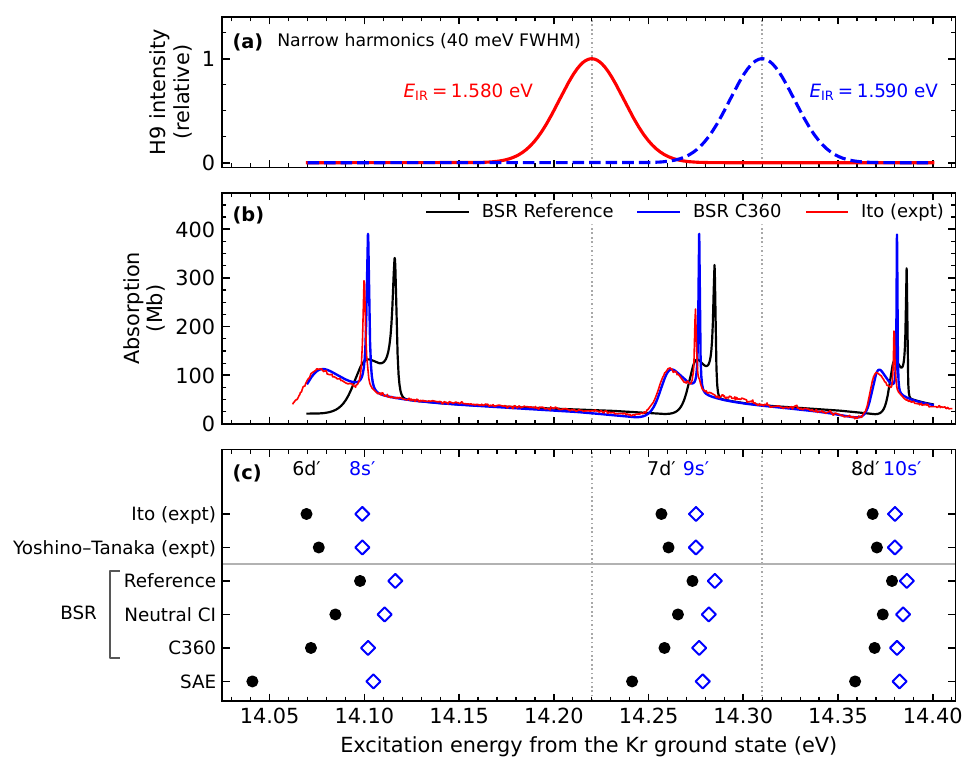}
\caption{H9 and Kr Rydberg series.
(a) Narrow H9 spectra for the two fundamental IR energies \mbox{$E_{\rm IR}=\hbar\omega$}. Vertical dotted lines through all panels mark their centers.
(b) Length-form photoabsorption cross sections for Reference and C360 models (Table~\ref{tab:1}) and digitized measurements of Ito~\cite{ito}.
(c) $n\mathrm{d}^\prime$ (circles) and $n\mathrm{s}^\prime$ (diamonds) positions from Ito's profile parameters~\cite{ito}, spectral features tabulated by Yoshino and Tanaka~\cite{yoshino}, fits to the scattering eigenphase sum for each BSR model on a common upper-threshold scale, and bound levels in the $j=1/2$ SAE potential.}
\label{fig:2}
\end{figure}

Figure~\ref{fig:2} shows the nominal H9 energies of 14.220 and 14.310~eV, which lie on either side of the $7\mathrm{d}^\prime$ and $9\mathrm{s}^\prime$ resonances.
These states lie outside the FWHM of the narrow harmonic (40~meV) and inside that of the reconstructed harmonic (350~meV).

An asymmetric absorption profile need not peak precisely at its resonance energy~\cite{fano}.
Since the resonances also lie in the $j=3/2$ continuum, rapid phase changes occur in electron scattering from Kr$^+$.
Using BSR input data, we obtained the scattering eigenphases with \texttt{STGF} and calculated the absorption spectra with \texttt{STGBF}~\cite{Badnell2018,bondyAtoms}.
We determined the BSR resonance positions and widths by fitting the $J^\pi=1^-$ eigenphase sum as a function of energy.

The root-mean-square (rms) deviation of the BSR models from Ito's values~\cite{ito} dropped from 16.4~meV in the Reference model to 9.5~meV in Neutral CI (in SAE, it was 14.1~meV).
Here, the 79 additional CSFs affected only the $1^-$ intermediate states, while the ionic target and the neutral ground state were left unchanged. 
In the C360 model, the rms deviation dropped to 1.9~meV.
Figure~\ref{fig:2}b shows that the shape of the calculated C360 photoabsorption spectrum compares well with that of Ito~\cite{ito}.
The widths of the $7\mathrm{d}^\prime$ and $9\mathrm{s}^\prime$ resonances were 15.7 and 0.85~meV in C360, compared with 16.5 and 0.86~meV from the measured profiles~\cite{ito,maedaKr}.
Instrumental broadening, which we did not include, may account for part of the remaining difference in shape.

\subsection{SB10 at the two measured energies}\label{sec:settings}

\begin{figure}[!tbp]
\centering
\captionsetup{aboveskip=3pt}
\includegraphics[width=\linewidth]{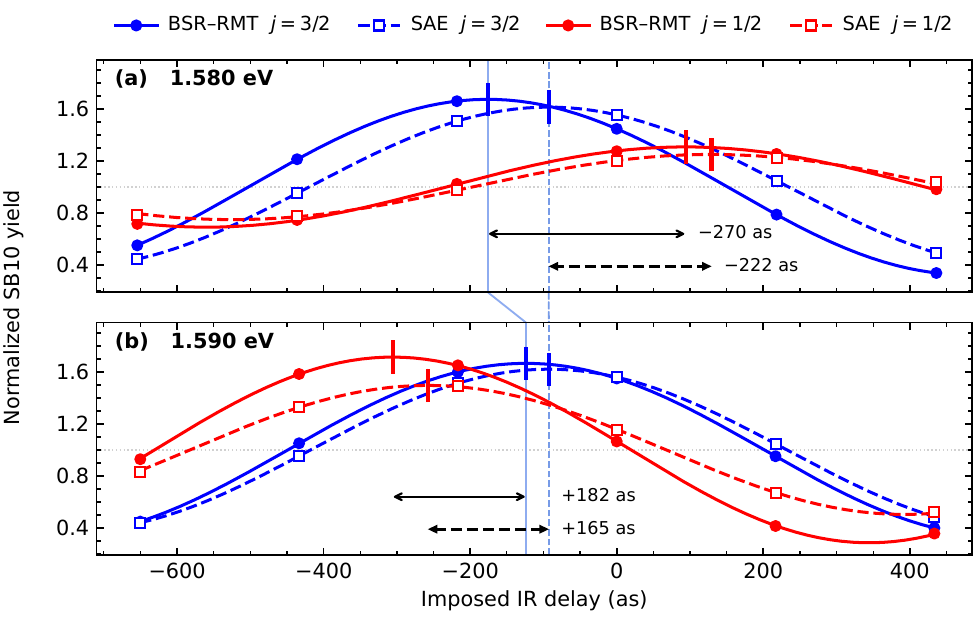}
\caption{SB10 yields with narrow harmonics at (a) 1.580 and (b) 1.590~eV.
The points give the integrated yields, each normalized to its own fitted mean $A_j$. The dotted horizontal lines mark $Y_j/A_j=1$.
The fits are indicated by the curves, and vertical ticks mark the maxima.
Black horizontal arrows indicate $t_{3/2}-t_{1/2}$ for Reference BSR--RMT (solid) and SAE (dashed).
The solid and dashed blue lines between panels show how the $j=3/2$ maxima move.}
\label{fig:3}
\end{figure}

With narrow harmonics (Fig.~\ref{fig:3}), the $j=3/2$ yield peaked first at 1.580~eV, while the $j=1/2$ peak occurred first at 1.590~eV.
Reference BSR--RMT and SAE thus predicted a reversal, but in the opposite direction to that measured in Ref.~\cite{biswas}.

\begin{table}[!tp]
\caption{SB10 delays $t_{3/2}-t_{1/2}$ (as) with the fields described in Sec.~\ref{sec:fields}. Positive delays correspond to a later $j=3/2$ peak. TD (time-dependent) denotes BSR--RMT for the first three models (Table~\ref{tab:1}) and SAE for the fourth. Also shown are results from second-order perturbation theory (PT). 
Dashes indicate unavailable results. Measurements and 95\% confidence intervals are from Table~I of Ref.~\cite{biswas}.}\label{tab:2}
\begingroup
\setlength{\tabcolsep}{3pt}
\renewcommand{\arraystretch}{1.16}
\newcommand{\na}{---}
\begin{tabular*}{\linewidth}{@{\extracolsep{\fill}}lcccccc@{}}
\toprule
 & \multicolumn{3}{c}{\textbf{1.580 eV}} & \multicolumn{3}{c}{\textbf{1.590 eV}}\\
\cmidrule(lr){2-4}\cmidrule(l){5-7}
 & \multicolumn{2}{c}{\small Narrow harmonics} & {\small Reconstructed train}
 & \multicolumn{2}{c}{\small Narrow harmonics} & {\small Reconstructed train}\\
\cmidrule(lr){2-3}\cmidrule(lr){4-4}\cmidrule(lr){5-6}\cmidrule(l){7-7}
\textbf{Model} & TD & PT & PT & TD & PT & PT\\
\midrule
Reference   & $-269.9$ & $-268.5$ & $-142.9$ & $+182.0$ & $+186.6$ & $+44.0$\\
Neutral CI  & \na      & $-291.0$ & $-141.1$ & $+171.9$ & $+169.7$ & $+44.9$\\
C360        & $-307.1$ & $-286.2$ & $-125.0$ & $+170.1$ & $+162.3$ & $+49.6$\\
SAE         & $-222.2$ & \na      & \na      & $+165.1$ & \na      & \na\\
\midrule
Experiment & \multicolumn{3}{c}{$+207.2\pm14.8$} & \multicolumn{3}{c}{$-66.0\pm7.8$}\\
\bottomrule
\end{tabular*}
\endgroup
\par\smallskip
\tablefooter{All TD fits used six delays except those for Neutral CI at 1.590~eV (five) and C360 at 1.580~eV (three).}
\end{table}

In PT, all three BSR models gave this same sequence with both pulse descriptions (Table~\ref{tab:2}).
The reconstructed train reduced the magnitude of the delay at both energies.
Despite the agreement with spectroscopy in Sec.~\ref{sec:resonances}, C360 gave $-125.0$ and $+49.6$~as for this train, compared with $+207.2\pm14.8$ and $-66.0\pm7.8$~as reported in the experiment~\cite{biswas}.
For this pulse, the contrasts $B_j/A_j$ in the fits to Eq.~\eqref{eq:delay} ranged from about 0.36 to 0.67, and the rms fitting residuals were less than 1.1\% of $B_j$.

\Needspace{5\baselineskip}
As a check on the two time-dependent approaches, we also examined SB12, for which H11 and H13 are above both thresholds.
Centering the collection windows at $12\,\hbar\omega-I_j$ gave fits with contrasts in the 0.80--0.86 range.
Reference BSR--RMT predicted delays of $+0.8$ and $-0.6$~as at 1.580 and 1.590~eV, respectively, while SAE predicted $+9.2$ and $+4.5$~as, all within the 95\% confidence intervals of Ref.~\cite{biswas}.

\subsection{Which SB10 yield maximum shifts?}\label{sec:motion}

A crossing by itself does not indicate which ionic peak moves. 
With narrow harmonics and fixed carrier-envelope phases (Fig.~\ref{fig:3}), the $j=1/2$ maximum in Reference BSR--RMT went from $+94$~as at 1.580~eV to $-306$~as at 1.590~eV.
It moved about 400~as earlier on the IR delay axis, compared with 387~as in SAE.
The blue lines between panels show that the $j=3/2$ maximum occurred 52~as later in BSR--RMT, but only 0.15~as later in SAE.

The motion of the $j=1/2$ peak also dominated in PT.
To investigate the role of atomic structure, we constructed 18 additional atomic models and carried out PT calculations with narrow harmonics at the two measured energies (Appendix~\ref{app:numerics}).
In this set of 21 models, the $j=1/2$ maximum moved 393--415~as earlier and the $j=3/2$ maximum 44--58~as later.
Using the reconstructed train with the three BSR models shown in Table~\ref{tab:1} gave smaller shifts in the same directions, 149--154~as earlier and 26--37~as later, respectively.

To test whether direct interchannel coupling was responsible for the $j=3/2$ motion, we repeated the Reference and Neutral CI calculations in PT with narrow harmonics.
In each $J^\pi$ sector of the Hamiltonian, we constructed projection operators $\hat P_j$ using the B-spline overlap matrix to project onto channels with a $4\mathrm{p}$-hole ionic parent of angular momentum~$j$.
We removed the direct field-free interchannel coupling $\hat P_{3/2}H_0\hat P_{1/2}$ and its adjoint, after which we rediagonalized the Hamiltonian.
The quadrupole coupling in the outer region linked to this part of the Hamiltonian was also excluded.
The indirect coupling associated with neutral perturbers and channels built on the $4\mathrm{s}$-hole target remained.
In C360, the two $4\mathrm{p}$-hole channel spaces overlap after antisymmetrization, so the same partition cannot be made unambiguously.

Removing the direct coupling reduced the $j=3/2$ shift from $+49$ to $+3$~as in Reference and from $+58$ to $+8$~as in Neutral CI.
The corresponding $j=1/2$ peak advances went from 407 to 408~as and from 403 to 442~as, respectively.
The relative delays still changed sign in the same direction in these modified models, with magnitudes differing by less than 15\% from the fully coupled values.

\subsection{Where does the order reverse?}\label{sec:scan}

\begin{figure}[!tp]
\centering
\begin{overpic}[width=\linewidth]{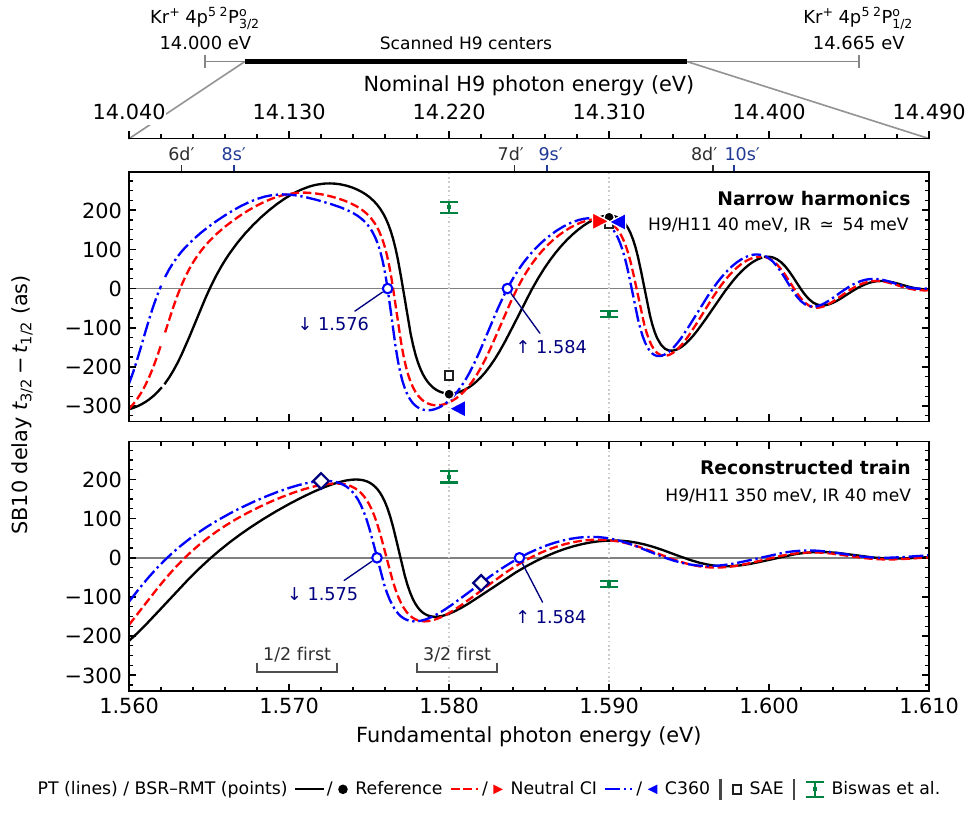}
\put(15.3,63.1){\sffamily\small\bfseries (a)}
\put(15.3,35.45){\sffamily\small\bfseries (b)}
\end{overpic}
\caption{SB10 delay for (a) narrow harmonics and (b) the reconstructed train.
The top strip locates the nominal H9 scan between the experimental thresholds~\cite{nistKr}. 
Ticks above (a) mark Ito's field-free resonance positions~\cite{ito}.
The lines give second-order PT results.
In (a), the centers of the black dots and tips of the red and blue triangles give BSR--RMT results for Reference, Neutral CI, and C360, respectively. Open squares denote SAE.
Green squares and vertical bars give the measurements and 95\% confidence intervals~\cite{biswas}.
Open circles mark the two C360 zeros bracketing 1.580~eV. Arrows indicate the direction of the sign change with increasing photon energy.
In (b), the open diamonds give the C360 predictions at 1.572 and 1.582~eV.
The brackets mark ranges 10~meV apart where all six curves give the measured sequence.}
\label{fig:4}
\end{figure}

In Fig.~\ref{fig:4}, we varied the fundamental photon energy from 1.560 to 1.610~eV in second-order PT for all three BSR models.
The delay crosses zero once from negative to positive between 1.580 and 1.590~eV on each of the six curves.
The crossing point occurs in the 1.584--1.586~eV range.
Going from narrow harmonics in panel (a) to the reconstructed train in panel (b) increased the crossing energy within a given model by 0.65--0.82~meV.
The inter-model spreads for narrow harmonics and the reconstructed train were both about 1.5~meV.
These spreads are small compared with the 10~meV step in IR energy.

\Needspace{7\baselineskip}
At the nearest lower-energy crossing on each curve (1.575--1.577~eV), the delay goes from positive to negative, the direction inferred from the measurements.
In the C360 model, the $j=3/2$ channel peaked first between 1.576 and 1.584~eV for narrow harmonics and between 1.575 and 1.584~eV for the reconstructed train.
The upward crossing shifted by 0.75~meV in C360, although both energies round to 1.584~eV.
On all six curves, the $j=1/2$ component peaks first between 1.568 and 1.573~eV, while a 10~meV increase (to 1.578--1.583~eV) puts the $j=3/2$ component first (brackets in Fig.~\ref{fig:4}b).
Biswas et~al.~\cite{biswas} observed this sequence at 1.58 and 1.59~eV.

\Needspace{6\baselineskip}
Figure~\ref{fig:4}a, corresponding to narrow harmonics, reveals a close correspondence between the upward (negative-to-positive) crossings and the $n\mathrm{d}^\prime$ series.
From left to right, the first three upward crossings occur at 1.562--1.565, 1.584--1.585, and 1.596--1.597~eV (ranges indicate inter-model spread), corresponding to nominal H9 positions close to the $6\mathrm{d}^\prime$, $7\mathrm{d}^\prime$, and $8\mathrm{d}^\prime$ centers, respectively (Fig.~\ref{fig:2}c).
For all nine such crossings, the corresponding $n\mathrm{d}^\prime$ resonance center in that BSR model lies within the FWHM of H9.
The intervening downward crossings, on the other hand, lie between successive pairs of resonances.
The delay with the reconstructed train varies more smoothly above 1.590~eV, with substantially smaller peak-to-peak variations.
In all three models, the first two upward crossings remain close to the corresponding resonances, whereas the third occurs after the nominal center of H9 has passed the $8\mathrm{d}^\prime$ resonance.

\subsection{Sensitivity of the delays}\label{sec:sensitivity}

The following checks indicate how sensitive the calculated delays at the two measured IR energies were to our modelling choices.
With the windows centered at the nominal SB10 energies, our qualitative conclusions held across a variety of models, propagation schemes, and pulse types.
These checks, however, do not establish an overall error bound.

\emph{Sampling in the fits.}
We omitted one IR delay at a time from both ionic traces for the 12 PT results in Table~\ref{tab:2}.
None of the 72 refits changed the relative delay by more than 3~as.

With narrow harmonics, PT and BSR--RMT differed by less than 5~as at both energies in the Reference model.
For C360 at 1.580~eV, however, the difference was 20.9~as.
Restricting the PT fit to the three delays used in BSR--RMT changed the PT result from $-286.2$ to $-288.7$~as, leaving an unexplained difference of 18.4~as.
For comparison, using just these three delays in the six-point BSR--RMT calculations changed the result by $-2.5$~as in Reference at 1.580~eV and by $+0.7$~as in C360 at 1.590~eV.

\emph{Propagation and probe intensity.}
In Reference BSR--RMT at 1.580~eV, an extra 12.8~fs of propagation changed the delay by less than 0.001~as.
We also increased $J_{\max}$ from 2 to 4, using the same three delays ($n=-3,-1,1$) for both cutoffs.
This changed the delays at 1.580 and 1.590~eV by $-0.9$ and $-0.2$~as, respectively.

At the original peak IR intensity, the free-electron ponderomotive energy $F_0^2/(4\omega^2)$ was about 5.7~meV, giving a scale for the shift of a diffuse Rydberg state.
Nearby dipole-coupled states can alter this shift.
In Reference BSR--RMT, reducing the peak IR intensity by a factor of four at 1.590~eV changed the delay from $+182.0$ to $+185.8$~as, close to the value obtained with PT ($+186.6$~as).

\emph{Atomic structure.}
All 21 atomic models gave the same ordering at each energy in PT with narrow harmonics.
The delays ranged from $-291.0$ to $-268.5$~as at 1.580~eV and from $+152.7$ to $+186.6$~as at 1.590~eV.

All 21 models used the same $4\mathrm{p}$-hole fine-structure splitting.
In C360, we replaced the adopted splitting of 0.6627~eV by the NIST value of 0.6658~eV~\cite{nistKr}, lowering $I_{3/2}$ by 3.1~meV with $I_{1/2}$ fixed.
We then rediagonalized the Hamiltonian and adjusted the position of the $j=3/2$ integration window in SB10.
This changed the delay by less than 0.04~as at either energy.

In a separate C360 PT calculation, we added the previously omitted bound-orbital mass--velocity, nuclear Darwin, and associated two-electron contact terms to the inner Hamiltonian.
These Breit--Pauli terms changed the delays by $+0.5$~as at 1.580~eV and $+6.0$~as at 1.590~eV.
Taken alone, the nuclear Darwin term, now for both bound and continuum $\mathrm{s}$ waves, gave changes of $+1.7$ and $-4.2$~as.
In both tests, we retained the original C360 orbitals and fixed the ionization thresholds at the values adopted in Sec.~\ref{sec:models}.
The wavefunctions, dipoles, and surface amplitudes reflected the additional Breit--Pauli terms.
As in the present RMT implementation, the outer electron was treated nonrelativistically.

\emph{Effect of pulse spectra and higher-order processes.}
To distinguish the effects of H9 and H11, we adjusted their Gaussian widths independently from 40 to 130~meV in 15~meV steps with the IR pulse fixed.
In the Reference model, broadening H9 alone to 130~meV decreased the magnitude of both delays by more than 100~as, whereas broadening H11 alone changed them by less than 3~as.
All three BSR models preserved the delay ordering in PT for every combination of widths tested.
In a separate test with the original IR pulse fixed, broadening both H9 and H11 from 40 to 350~meV shifted the crossing between 1.580 and 1.590~eV up by 1.1--1.4~meV.

In SAE, we also tested the pulse-train form used in the theoretical calculations of Biswas et~al.~\cite{biswas}.
We chose $\tau_T=30$~fs and $T_{\rm IR}=80$~fs, giving harmonic and IR widths of about 80 and 74~meV, respectively.
At both energies, the signs agreed with the narrow-harmonic SAE results in Table~\ref{tab:2}.

For the reconstructed train, we extended PT to sixth order in the transition amplitude ($J\leq4$), allowing for one XUV absorption and up to five IR interactions in all time orderings.
H7 and H13 enter at fourth order and H5 and H15 at sixth order.
All three models preserved the reversal ordering between 1.580 and 1.590~eV.
Relative to second order, the two delays changed by $+27.2$ and $+17.3$~as in the Reference model.
In Neutral CI and C360, the changes were less than 6~as in magnitude.

\FloatBarrier
\section{Discussion}\label{sec:discussion}

The prominent motion of the $j=1/2$ peak does not require direct interchannel coupling.
Even in SAE, which treats the two channels independently, H9 can directly excite Rydberg states converging to the $j=1/2$ limit and the IR probe can ionize these states.
This pathway persisted, as described in Sec.~\ref{sec:motion}, after direct field-free interchannel coupling was removed.
With coupling present, these Rydberg states can autoionize into states of the same energy and symmetry in the $j=3/2$ continuum.
H9 itself can also directly populate this continuum. 
Both paths can influence the phase of the final $j=3/2$ SB10 amplitude.
The diminished motion of the $j=3/2$ peak in the PT test (Sec.~\ref{sec:motion}) suggests that direct interchannel coupling accounts for most of this movement in Reference and Neutral CI with narrow harmonics.
Removing direct interchannel coupling in this way modifies both the intermediate and final scattering states.
Thus, the $j=3/2$ shift cannot be attributed with certainty to a single resonance or to the spin--orbit operator alone.

The choice of pulse description strongly affected the delays but hardly moved the crossing between 1.580 and 1.590~eV (Fig.~\ref{fig:4}).
In C360, the reconstructed train more than halved the magnitude of the delay at 1.580~eV, from 286.2 to 125.0~as.
At the same time, the interval over which the $j=3/2$ component peaks first widened slightly.
The smoother variation in Fig.~\ref{fig:4}b above 1.590~eV can be attributed at least in part to the broader XUV harmonics. The IR bandwidth and overall train shape may also contribute.

In the monochromatic limit with two pathways, the phase difference between H9 and H11 cancels in the calculation of the relative delay.
With finite pulses, however, Isinger et~al.~\cite{isinger} demonstrated that different group delay dispersions in adjacent harmonics can also affect the extracted delays.
This type of contribution need not cancel if a particular resonance gives the two ionic channels different weights across the harmonic spectrum.
Without detailed knowledge of the complex harmonic spectra at the target, we cannot quantify this effect for the measurements of Ref.~\cite{biswas}.

Biswas et~al.~\cite{biswas} discussed the sensitivity of the crossing to the ionic splitting and the harmonic bandwidth.
Their SAE binding energies for $j=3/2$ and $1/2$ were 14.148 and 14.791~eV, respectively (splitting 0.643~eV), compared with about 14.000 and 14.666~eV in our SAE calculations (splitting 0.666~eV).
At 1.580 and 1.590~eV, the nominal H9 energies thus lie 0.571 and 0.481~eV below their upper threshold, compared with about 0.446 and 0.356~eV below ours.
Reducing the fundamental photon energy by 30~meV in their comparison lowers the nominal H9 energy by a further 270~meV.
In their Fig.~7, they also used a longer, spectrally narrower train to better resolve the energy dependence of the SB10 phase.

Even C360, with resonance positions and absorption profiles closely matching experiment, predicted the opposite peak ordering at each measured energy.
The absorption spectrum constrains the intermediate resonances but does not determine the subsequent IR transition amplitudes.

With the reconstructed train, C360 gave $+196.3$ and $-64.3$~as at 1.572 and 1.582~eV, respectively (open diamonds in Fig.~\ref{fig:4}b).
Both delays fall within the 95\% confidence intervals reported by Biswas et~al.~\cite{biswas} at fundamental photon energies 8~meV higher.
For a 10~meV step, we found such agreement only across the first positive-to-negative crossing in Fig.~\ref{fig:4}. The corresponding energies depend on the model and pulse description.

Lowering the fundamental by 8~meV shifts the nominal H9 and H11 energies down by 72 and 88~meV, respectively, and both SB10 windows by 80~meV.
At 1.580 and 1.590~eV, lowering H9 alone by 72~meV in the reconstructed train gave $-130.5$ and $+54.4$~as in C360.
Neither sign changed for H9 shifts of up to 100~meV in either direction.

Lowering only the two integration windows by 80~meV gave $+189.5$ and $-75.0$~as, both just outside the reported intervals.
Conversely, lowering the fundamental by 8~meV while keeping the original windows reversed neither sign.
At fixed $E$, the 40~meV IR spectrum selects only part of the 350~meV H9 spectrum, near $\epsilon_X=E-\hbar\omega$ in Eq.~\eqref{eq:amplitude}.
Moving the windows thus changes which intermediate energies we probed.
In these two tests the nominal SB10 energies lay outside the windows.
At the measured energies, shifting both windows by $+20$ or $-20$~meV preserved both signs in all three models.
The experimental window centers and harmonic spectra would help make a more direct comparison.

Within a scan at a given energy, the common timing offset cancels in the relative delay between the peaks of the ionic channels.
One way to track a maximum between scans at different energies would be to measure each SB10 peak relative to, e.g., the $j=3/2$ peak of SB12 that is recorded in the same scan.
We would then need to know how that reference peak moves, which would likely require knowledge of how the H11--H13 phase difference and the SB12 atomic phase change between scans.
The small spacing between the SB12 peaks~\cite{biswas}, by itself, does not determine how far either peak moves.

\section{Conclusions}\label{sec:conclusions}

We used a pump-probe RABBITT scheme to study resonant effects in the two fine-structure components of SB10 in krypton.
In second-order PT we obtained several reversals, or crossings, in the time ordering of the two maxima as H9 traversed the $n\mathrm{s}^\prime$ and $n\mathrm{d}^\prime$ series converging to the $j=1/2$ threshold.
With narrow harmonics, the positions of the first three upward crossings (where $t_{3/2}-t_{1/2}$ changes from negative to positive) were close to the $n\mathrm{d}^\prime$ resonances.
Between 1.580 and 1.590~eV, the delay changed from negative to positive on all six PT curves. Within each model, the crossing moved by less than 1~meV when we changed pulse descriptions (Fig.~\ref{fig:4}).
At both energies, BSR--RMT, SAE, and PT gave the opposite peak ordering to that measured by Biswas et~al.~\cite{biswas}.
The nearest lower-energy crossing had the positive-to-negative direction inferred from the measurements.

For C360 with the reconstructed train, lowering the fundamental photon energy by 8~meV and recentering the windows accordingly brought both calculated delays within the reported 95\% confidence intervals.
At the measured photon energies, lowering only the photoelectron integration windows by 80~meV gave the measured ordering, with both delays just outside those intervals.
This shift placed the nominal SB10 centers outside the 100~meV windows.
Lowering H9 alone by 72~meV preserved both signs in C360.
Shifting the windows by $\pm20$~meV preserved both signs in all three models.
The experimental window centers and harmonic spectra would help assess the role of energy selection in the discrepancy.

With narrow harmonics and fixed carrier-envelope phases, the calculated reversal between 1.580 and 1.590~eV was primarily due to the $j=1/2$ peak moving about 400~as earlier in both Reference BSR--RMT and SAE.
The $j=3/2$ maximum moved 52~as later in Reference BSR--RMT and was nearly stationary in SAE.
In PT with Reference and Neutral CI, removing direct interchannel coupling greatly reduced the movement of this peak, although the relative delay still changed sign.
A sensitive test of interchannel coupling could be to track the movement of this peak relative to a stable timing reference.

\authorcontributions{A.T.B. and K.B. designed the study, performed the calculations, and analyzed and interpreted the results. A.T.B. prepared the initial manuscript. Both authors have read and approved the manuscript.}
\funding{
This work was supported by the National Science Foundation under grant 
\hbox{PHY-2408484}. Computational resources were provided through ACCESS project MCA08X034 on Stampede3 at the Texas Advanced Computing Center and Expanse at the San Diego Supercomputer Center, and through Frontera allocation PHY20028 at the Texas Advanced Computing Center.}
\dataavailability{The relevant data are in the manuscript with the raw data available from the corresponding author upon reasonable request. The BSR--RMT interface utilities used here are described in Ref.~\cite{bondyMulti} and are available at \url{https://github.com/AaronTBondy/BSR-RMT-interface}.}
\acknowledgments{We thank D.~Biswas and co-workers for the measurements that motivated this study and A.~Sandhu for helpful correspondence clarifying the pulse parameters, particularly the harmonic and probe bandwidths.
OpenAI Codex v6 was used to edit and polish the manuscript and, as described in the Methods section, to implement the PT equations, to generate additional atomic models according to our specifications, and to generate Python scripts for plotting.
The authors have reviewed and verified the output and take full responsibility for the content of the manuscript.}
\conflictsofinterest{The authors declare no conflicts of interest.}

\Needspace{12\baselineskip}
\appendix
\section{Stationary calculation and additional atomic models}\label{app:numerics}

\textit{Two-photon amplitudes in PT.}
For the second photon interaction, we applied the dipole operator $D_z$ in both the inner and outer regions to couple the intermediate states to the final scattering state.
The long-range source~\cite{bendaMP} was tapered beyond 40~a.u. according to $\exp[-((r-40)/460)^8]$, where $r$ is in a.u.
On the standard grid, radial amplitudes were extracted at about 850~a.u., before the absorber, and were then multiplied by the square root of the electron speed to give energy normalization.
Doubling the 6144-point radial grid and increasing the taper scale from 460 to 900~a.u. changed the two Reference delays by less than 0.004~as each.

At fixed real $E$, we integrated Eq.~\eqref{eq:amplitude} along $\epsilon_X=x+i\eta$, with $\epsilon_I=E-x-i\eta$ and $\eta=16$~meV.
We evaluated both spectra, the delay factor, and the two time orderings at these complex energies.
The offset moves the integration path away from the intermediate-state poles without broadening the resonances.
We used an 8~meV step across H9 and H11 and a 2.5~meV step in $E$.
For C360, we varied $\eta$ (16 and 12~meV) and the step in $x$ (8 and 4~meV) independently over these two bands.
For both pulse descriptions, the delays at 1.580 and 1.590~eV changed by less than 0.01~as and the two crossings bracketing 1.580~eV by less than 0.001~meV.
For the test in Sec.~\ref{sec:discussion}, we translated the complex electric-field spectrum of H9 in 0.1~meV steps, preserving its shape and leaving the other harmonics and IR pulse unchanged.

\textit{Delay crossings.}
For the scans in Fig.~\ref{fig:4}a,b, we varied the fundamental IR photon energy in steps of 0.25~meV or less.
Where the relative delay changed sign between successive steps, we used Brent's method~\cite{brent1971} to locate the photon energy at which the two fitted maxima coincided.
The ionic contrasts $B_j/A_j$ exceed 0.13 throughout both scans in Fig.~\ref{fig:4}.
Omitting one pump-probe delay at a time from the fits in panel (b) moved the crossing between 1.580 and 1.590~eV by at most 0.05~meV. In two of the six C360 refits, two additional crossings appeared near the shallow minimum at 1.607~eV.

\textit{Additional structure calculations.}
In 14 of the 18 supplementary models we considered, the same 18 electron--ion channels as in the three models listed in Table~\ref{tab:1} were used, while the included configurations were varied.
Examples include 1399 localized $1^-$ functions in one model, 230 additional $2^+$ functions in another, and ionic expansions of 81 and 53 CSFs for the $4\mathrm{p}$-hole levels with $j=3/2$ and $1/2$, respectively, in a third.
Two models added one even-parity ionic level ($j=1/2$), yielding 23 channels, and two added a pair of odd-parity levels ($j=3/2,1/2$), giving 31 channels.

\begin{small}
\setlength{\bibsep}{5pt plus 1pt minus 1pt}
\interlinepenalty=10000
\bibliographystyle{unsrtnat}
\bibliography{references}
\end{small}
\end{document}